\documentclass[aps,prl,longbibliography,twocolumn,superscriptaddress,amsmath,amssymb,floatfix]{revtex4-2}
\usepackage[english]{babel}
\usepackage{graphicx} 
\usepackage{ragged2e}
\usepackage{mathtools}
\usepackage{array}
\usepackage{xcolor}
\usepackage[dvipsnames]{xcolor}
\usepackage{braket}
\usepackage{comment}
\usepackage{makecell}
\usepackage[export]{adjustbox}\newcolumntype{H}{>{\setbox0=\hbox\bgroup}c<{\egroup}@{}}
\usepackage[normalem]{ulem}
\usepackage{amsmath,amssymb}
\usepackage{tabularray}
\usepackage{tikz}
\usetikzlibrary{arrows.meta}
\usepackage[colorlinks=true,linkcolor=blue,citecolor=blue,urlcolor=blue]{hyperref}

\definecolor{afmcolor}{RGB}{205,212,250}
\definecolor{amcolor}{RGB}{185,255,205}
\begin{document}
\title{From Altermagnetic Multipoles to Charge and Pairing Order}
\author{Ludovica Zullo*$^{\dagger}$}
\affiliation{Institut f\"ur Theoretische Physik und Astrophysik and W\"urzburg-Dresden Cluster of Excellence ctd.qmat,
Universit\"at W\"urzburg, 97074 W\"urzburg, Germany}
\author{Kirill Parshukov*}
\affiliation{Max Planck Institute for Solid State Research, Heisenbergstrasse 1, D-70569 Stuttgart, Germany}
\author{Andreas P. Schnyder}
\affiliation{Max Planck Institute for Solid State Research, Heisenbergstrasse 1, D-70569 Stuttgart, Germany}
\author{ Giorgio Sangiovanni}
\affiliation{Institut f\"ur Theoretische Physik und Astrophysik and W\"urzburg-Dresden Cluster of Excellence ctd.qmat,
Universit\"at W\"urzburg, 97074 W\"urzburg, Germany}
\author{Lorenzo Del Re$^{\dagger}$} 
\affiliation{Institut f\"ur Theoretische Physik und Astrophysik and W\"urzburg-Dresden Cluster of Excellence ctd.qmat,
Universit\"at W\"urzburg, 97074 W\"urzburg, Germany}
\date{\today}

\begin{abstract}
Altermagnets exhibit a hierarchy of primary N\'eel order and secondary magnetic orders with distinct spatial symmetries. Is such a non-conventional structure specific to magnetism, or does this generalize to other kinds of spontaneous broken-symmetry phases?  We address this question through the Shiba transformation of a two-dimensional Hubbard model whose secondary magnetic order has $d$-wave symmetry. Remarkably, the mapping yields uniform $s$-wave pairing accompanied by a staggered $d$-wave component, or charge density wave order with secondary charge multipoles, depending on the N\'eel-vector orientation. Our symmetry analysis establishes these correspondences and shows how Dirac crossings and spin-orbit-induced topological gaps carry over to the dual spectra. Beyond the present model, our symmetry-based link to altermagnets opens a new route in the search for materials hosting hierarchies of charge and pairing orders.
\end{abstract}

\maketitle

\noindent
\textit{Introduction}---In a collinear altermagnet, the magnetic moments on the two sublattices point in opposite directions and cancel. Yet even without spin-orbit coupling, spin-up and spin-down electrons can have different energies at the same momentum~\cite{Smejkal2022Landscape}. Which spin has the higher energy therefore depends on the direction of the momentum~\cite{Krempasky2024Splitting}. The anisotropic spin splitting enables spin-polarized transport~\cite{Gonzalez2021SpinSplitter}.

\begin{figure}[t]
    \centering
    \includegraphics[width=\linewidth]{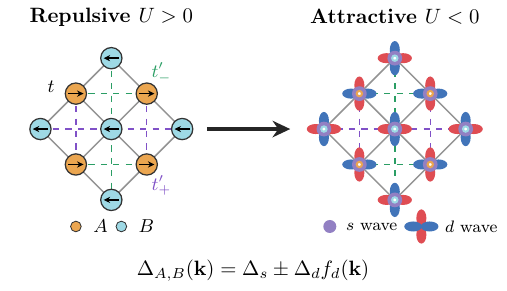}
    \caption{Shiba mapping of altermagnetic order into superconductivity. Transverse N\'eel order maps onto uniform onsite $s$-wave pairing, while the secondary magnetic multipole maps onto a coexisting $d$-wave pair-density-wave component whose opposite signs on sublattices $A$ and $B$ are denoted by $\pm$ in $\Delta_{A,B}(\mathbf{k})=\Delta_s\pm\Delta_d f_d(\mathbf{k})$.
    }
    \label{fig:shiba_overview}
\end{figure} 
\noindent 
The momentum-space pattern of the splitting is determined by spin-group symmetries:
it retains its sign under crystal operations that preserve the spin sublattices and reverses sign under those that exchange them. Depending on these symmetries, the splitting can have $d$-, $g$-, or $i$-wave character~\cite{Smejkal2022Beyond}. The primary N\'eel order, with its $s$-wave form factor, can thus be accompanied by secondary magnetic order with a distinct angular dependence~\cite{McClarty2024Landau}. 

\noindent Experiments across several material families have revealed that a spatial structure can also be found in charge and superconducting order. Charge modulations with a $d$-wave form factor have been identified in underdoped cuprates~\cite{Fujita2014DensityWave}, while superconducting gap variations within the unit cell have been observed in FeTe$_{0.55}$Se$_{0.45}$~\cite{Kong2025PairModulation}. Evidence for pair-density-wave states has also been reported in cuprates~\cite{Du2020PDW}, UTe$_2$~\cite{Gu2023PDW}, NbSe$_2$~\cite{Liu2021PDW}, and kagome superconductors~\cite{Chen2021PDW,Deng2024PDW}. 
This growing experimental landscape of spatially structured condensates calls for mechanisms that generate symmetry-distinct orders without requiring them to be independently favoured or induced by external fields. \textit{Can a primary $s$-wave charge density wave or superconducting condensate itself lead to secondary orders of different spatial symmetry, as N\'eel order does in altermagnets?}

\noindent In this Letter, we investigate this hierarchy through the Shiba transformation of a Hubbard model supporting altermagnetism. In the standard half-filled bipartite Hubbard model with hopping between opposite sublattices, this transformation relates repulsive and attractive interactions~\cite{Shiba1972}. We extend this construction to the sublattice-dependent second-neighbor hopping of the altermagnetic model and trace its primary and secondary orders into the charge and pairing channels. 


\noindent Using spin-point-group symmetry, we classify the magnetic bilinears and their dual charge and pairing channels~\cite{meixner2026degeneraciesdensitymagneticpairing}. In the model studied here, the secondary magnetic order has $d$-wave symmetry. Transverse N\'eel order maps onto uniform $s$-wave pairing accompanied by staggered $d$-wave pairing correlations [Fig.~\ref{fig:shiba_overview}]. Longitudinal order instead yields a primary charge density wave (CDW) with secondary charge multipoles. The transformed second-neighbor hopping is spin dependent, identifying a microscopic ingredient for realizing this hierarchy in an attractive model.

\noindent Furthermore, we track how symmetry-protected spin-polarized Dirac crossings and their orientation-dependent response to spin-orbit coupling carry over to the dual spectra~\cite{Parshukov2025Crossings,Del_Re_PRR_2025, PhysRevLett.134.096703}. For longitudinal order, the considered perturbation opens topological gaps, mapping the spin Chern number onto a particle--hole sector topological invariant within a fixed dual-spin sector of the CDW state. For transverse order, the considered symmetry-allowed perturbation shifts the crossings without gapping them and maps onto sublattice-staggered singlet pairing. Our symmetry-resolved dictionary turns the rapidly expanding knowledge of altermagnets into a guide for the search for materials hosting unconventional, hierarchical pairing states.

\noindent \textit{Altermagnetic model}---We consider a two-dimensional Hubbard model adapted to host altermagnetic (AM) states \cite{Das2024Hubbard,Del_Re_PRR_2025}. In particular, a bipartite square lattice, with sublattices A and B and with nearest (n.n.) and next-to-the-nearest (n.n.n.) neighbor hopping (see Fig. \ref{fig:shiba_overview}) is given by
\begin{equation}
H = \sum_{ij\sigma} t_{ij} c^{\dagger}_{i\sigma}c_{j\sigma} + U \sum_{i} \Big(n_{i\uparrow}-\tfrac{1}{2} \Big)\Big(n_{i\downarrow}-\tfrac{1}{2} \Big).
    \label{eq:hamiltonian}
\end{equation}

To explicitly break translational invariance, we consider a n.n.n. hopping processes ($t_{n.n.n.}^{a} = -t'\,[1 \pm (-1)^{a}\delta]$, with $(-1)^{a} = -1\,(+1)$ for $a = A\,(B)$).

A mean-field decoupling of the interactions reads to a simplified $2\times2$ Hamiltonian:
\begin{equation}
    H_{k\sigma} = 
    \begin{pmatrix}
    F_A(k)+ \Delta\sigma & -t f(k) \\
    -t f^{*}(k) &  F_B(k)- \Delta\sigma 
    \end{pmatrix},
    \label{eq:1}
\end{equation}
where $\sigma=\pm1$ is the spin, 
$f(k)=-2t\cos[(k_x + k_y)/2]-2t\cos[(k_x - k_y)/2]$ being
the n.n., $F_A(k) = -2t^{'} [1 + (-1)^{a} \delta] \cos(k_x)  -2t^{'} [1-(-1)^{a} \delta] \cos(k_y)$ and 
$\Delta=U m/2$ is the Hartree term coming from the interaction, with $m$ being the staggered magnetization. 
\begin{figure*}
    \centering
    \includegraphics[width=0.9\linewidth]{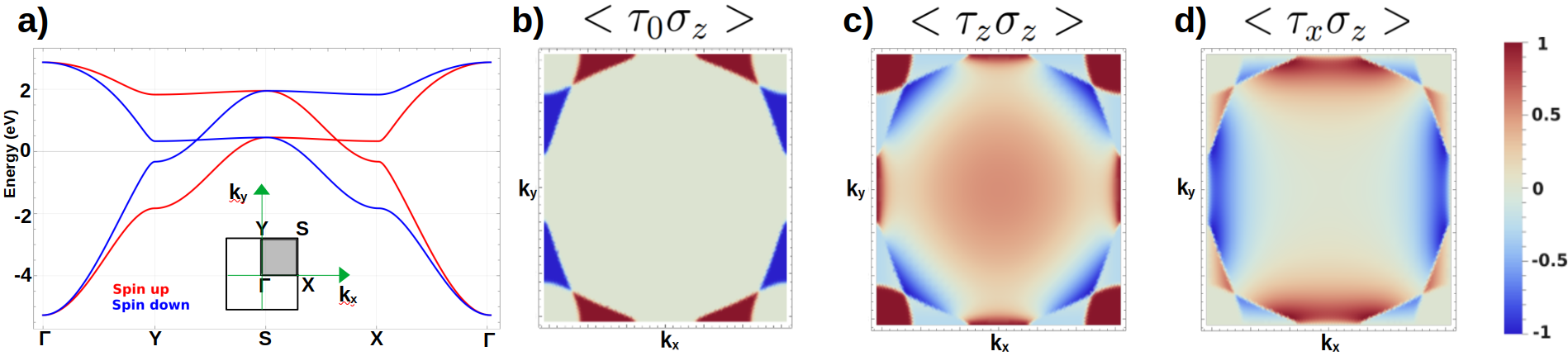}
    \caption{a) Band structure of the model plotted in the Brillouin zone (inset) with the choice of the parameters $ t^{'}/t = 0.3 $ and $ \delta = 0.9, \Delta/t = 3/4$. Spin up (red solid line), spin down (blue solid line). (b-d)Mean values in the momentum space ($k_x,k_y$) of the magnetic bilinears in the Hamiltonian's basis: b)$\langle \tau_0\sigma_z\rangle$ the momentum space distribution of staggered densities of up and down fermions.  c)$\langle \tau_z\sigma_z\rangle$ the momentum space distribution of the staggered magnetization d) $\langle \tau_x\sigma_z\rangle$ the momentum space distribution of the spinfull altermagnetic sublattice hopping. The color bar represents the spin: up (red), down (blue).}
    \label{fig:2}
\end{figure*}
The spin up (red), spin down (blue) bands are plotted in Fig. \ref{fig:2} (a) with the choice of the parameters $ t^{'}/t = 0.3 $ and $ \delta = 0.9, \Delta/t = 3/4$.

\textit{Symmetry analysis}---\label{sym_anlysis}The model 
exhibits symmetries of the altermagnetic spin-point group $G^S = \mathbf{b}^{\infty} \times {}^{\bar{1}}4 {}^1m {}^{\bar{1}}m$~\cite{https://doi.org/10.1002/pssb.2220100206,doi:10.1098/rspa.1966.0211,10.1063/1.1708514,LITVIN1974538,Yang2021SymmetryIA,Smejkal2022Landscape,PhysRevX.12.021016}. Collinear magnetic order is described by the spin-only subgroup $\mathbf{b}^{\infty} = \text{SO(2)} + (\mathcal{T}2_{\perp}||E) \text{SO(2)}$, where SO(2) is the spin rotational symmetry group about the quantization axis represented as $(R_{\phi}||E)$. The notation $(R_{s}||R_r)$ separates spin and spatial transformations. The operation $(\mathcal{T}2_{\perp}||E)$ is an antiunitary symmetry that combines time-reversal with the two-fold spin rotation about an axis perpendicular to the order direction. The crystalline symmetries are generated by the spin-preserving mirror reflection $(E||M_x)$ and  four-fold rotation followed by a spin flip $(2_{\perp}||4_z)$, which exchanges magnetic sublattices $A$ and $B$ 
[see Fig.~\ref{fig:shiba_overview}]. 

We consider bilinears $ O(k) = \psi_k^{\dagger}\mathcal{O}_{\alpha\beta }(k)\psi_k$ in the sublattice-spin basis  $\psi_k = (c_{kA\uparrow}, c_{kA\downarrow},c_{kB\uparrow},c_{kB\downarrow})^T$, where $\mathcal{O}_{\alpha\beta}(k) = f(k)\mathcal{O}_{\alpha\beta}$ factorizes into a momentum-dependent $f(k)$ and a direct product of Pauli matrices $\mathcal{O}_{\alpha\beta}=\tau_{\alpha}\sigma_{\beta}$. Matrices $\tau$ and $\sigma$ correspond to sublattice and spin. We classify the bilinears according to the irreducible co-representations of $G^S$~[see Appendix~\ref{appendix_bilinear_classification}]~\cite{xiao2023spin,ren2023enumeration,jiang2023enumeration,chen2023spin,schiff2023spin}. Besides the nonmagnetic invariants, we identify three symmetry-allowed magnetic bilinears, i.e., terms breaking the parent point group $4mm$ (C$_{4\text{v}}$) symmetries
\begin{align}
    \mathcal{O}_{0z}(k)&= (k_x^2 - k_y^2)\tau_0\sigma_z, \label{O0z}  \\ 
    \mathcal{O}_{xz}(k)&= (k_x^2 - k_y^2)\tau_x\sigma_z,\label{Oxz} \\
    \mathcal{O}_{zz}(k)&= \tau_z\sigma_z.\label{Ozz} 
\end{align}
Here, $\mathcal{O}_{zz}(k)$ corresponds to the N\'eel order, and  $\mathcal{O}_{0z}(k)$, $\mathcal{O}_{xz}(k)$ are higher-order ($d$-wave) magnetic multipoles.

The mean value of the magnetic terms of the Pauli strings $\mathcal{O}_{0z}$, $\mathcal{O}_{zz}$ and $\mathcal{O}_{xz}$ in the basis of the model Hamiltonian are shown in Fig. \ref{fig:2} for both spin channels.
The bilinear $\tau_{0}\sigma_{z}$ is a sublattice-independent spin polarization: it is diagonal in both spin and sublattice, and therefore preserves the sublattice sector.
The mean value of $\tau_{0}\sigma_{z}$ is depicted in Fig. \ref{fig:2} (b) and represents the momentum space distribution of staggered densities of up and down fermions. 
The second magnetic bilinear $\tau_{z}\sigma_{z}$ is also diagonal in spin, but carries opposite sign on the two sublattices, therefore encoding the staggered magnetization of the altermagnetic model.
The mean value of $\tau_{z}\sigma_{z}$ in Fig. \ref{fig:2} (c) yelds the momentum space distribution of the staggered magnetization. Lastly, $\tau_{x}\sigma_{z}$ is the spinfull intersublattice hopping. Its mean value is depicted in Fig. \ref{fig:2} (d). We can immediatly infer that this bilinear has a \textit{d}-wave form, representing the altermagnetic spin-density splitting. 

From this analysis we can derive the prominent actors at play in the altermagnetic Hamiltonian.
The primary order parameter is the Néel vector coming from the staggered magnetization that has an \textit{s}-wave symmetry. On the other hand, the AM model has a secondary order parameter: the altermagnetic spin-density splitting. This marks a difference with respect to the simple antiferromagnetic case, yielding a \textit{d}-wave counterpart. The simultaneous presence of these two different order parameters sparked a question: \textit{what is the fate of the AM order parameters if the repulsive Hubbard model is mapped into an attractive one?}

\textit{Shiba duality}---To answer this question, we have to recall the antiferromagnetic case. 
The magnetic repulsive Hubbard model can be mapped onto the attractive Hubbard model by means of a partial particle-hole transformation, first introduced by Shiba~\cite{Shiba1972}. Under this so-called Shiba transformation, the Hubbard interaction changes sign, $U\to -U$~\cite{Shiba_Sangiovanni_1_PhysRevB.101.155148,Shiba_Sangiovanni_General_PhysRevResearch.6.033061}.
In the standard antiferromagnetic (AFM) case, the staggered longitudinal spin density maps onto a charge-density-wave (CDW) amplitude $\rho_{\mathrm{CDW}}$, while the staggered transverse spin operators map onto the uniform singlet superconducting pairing operator $\Delta$. 
Hence the three-component N\'eel order parameter of the repulsive ($U>0$) model, $\mathbf{N}=(N^x,N^y,N^z)$, is mapped one-to-one onto the pseudospin triplet of the attractive ($U<0$) model, $(\mathrm{Re}\,\Delta,\ \mathrm{Im}\,\Delta,\ \rho_{\mathrm{CDW}})$. The primary order is a single vector order parameter that is antiferromagnetic on the repulsive side and mixed \textit{s}-wave superconductivity + CDW on the attractive side, the two being degenerate partners exactly at half filling.
The application of Shiba duality to altermagnetic band splitting
has recently been formulated in terms of $\eta$-pseudospin
order~\cite{Lin2026Shiba}. We now track this correspondence
for the individual magnetic bilinears of our model.

Now we investigate what happens to the magnetic invariants if a Shiba transformation is appiled on the AM Hubbard model. On a bipartite lattice with sublattices $A$ and $B$, one leaves the spin-up fermions untouched and applies a particle-hole conjugation, dressed with a staggered phase, to the spin-down fermions only. 
Under this transformation the on-site occupation $n_{i\downarrow}=c^{\dagger}_{i\downarrow}c_{i\downarrow}$ maps to $1-n_{i\downarrow}$, so that the Hubbard interaction changes sign, $U\,n_{i\uparrow}n_{i\downarrow}\to -U\,n_{i\uparrow}n_{i\downarrow} + \text{const}$, while the nearest-neighbor hopping amplitude $t$ is left invariant.
Equivalently, in momentum space the staggered phase $\epsilon_i=e^{i\mathbf{Q}\cdot\mathbf{r}_i}$ acts as a momentum shift by $\mathbf{Q}$, combined with $\mathbf{k}\to-\mathbf{k}$ from the Hermitian conjugation.
In terms of the A and B sublattice, the momentum space Shiba transform of the bipartite square lattice yelds:
\begin{align}
&c_{Ak\uparrow} \;\longrightarrow\; c_{Ak\uparrow}, \qquad
c_{Bk\uparrow} \;\longrightarrow\; c_{Bk\uparrow},\\
&c_{Ak\downarrow} \;\longrightarrow\; c^{\dagger}_{A-k\,\downarrow} \qquad
c_{Bk\downarrow} \;\longrightarrow\; -c^{\dagger}_{B-k\,\downarrow}.
    \label{eq:shiba_k_sublattice}
\end{align}
Thus, the Shiba retains the $\sigma=\uparrow$ components in both sublattice channels. Instead, $\sigma=\downarrow$ components are mapped in the momentum space as $k\xrightarrow{}-k$ and only sublattice B changes sign under the Shiba.

\textit{Shiba duality in the BdG picture}---We now analyze the Shiba-transformed bilinear operators. To account for different possible choices of the Néel vector, we Shiba-mapped other two sets of symmetry-related bilinear operators involving $\sigma_x$ and $\sigma_y$.   
We note that the mapped operators $\mathcal{\tilde O}$ can be naturally written in the Bogoliubov-de-Gennes (BdG) formalism:

\begin{equation}
    \sum_{k} \psi^{\dagger}_k \mathcal{O}(k)\psi_k = \frac{1}{2}\sum_{k} \tilde \psi^{\dagger}_k \mathcal{\tilde O}(k)\tilde \psi_k + \text{const}.
    \label{eq:BdG_operators}
\end{equation}
This notation is convenient as they already retain the particle/hole symmetry since $\tilde \psi_k = (
         \psi_k,
         \psi^{\dagger}_{-k})^T$
is the Nambu spinor. 
The BdG matrix takes the form:
\begin{equation}
    \mathcal{\tilde O}(k) = \begin{pmatrix}
        M(k) & \Delta \\
        -\Delta^{*} & -M^{T}(-k)
    \end{pmatrix},
    \label{eq:BdG_matrix}
\end{equation}
where the diagonal terms represent the electron and hole sectors, while the off-diagonal terms are the electron-hole pairings.
The BdG matrix representation of each operator $\tilde{\mathcal O}_{\alpha\beta}(\mathbf{k})$ is a Pauli
string acting on the Nambu ($\zeta$), sublattice ($\tau$) and spin ($\sigma$) spaces, in this order $\tilde{\mathcal O}_{\alpha\beta}(\mathbf{k}) = \pm\,\zeta_j\tau_l\sigma_m$.
Here $j\in\{0,x,y,z\}$ and $l,m$ the sublattice and spin indices of the transformed fermions.
In Table~\ref{tab:magnetic_bilinears} we summarize
the results obtained for the Shiba-transformed magnetic bilinears in the BdG picture.
We immediately notice that all the $\mathcal{O}_{\alpha\beta}=\tau_\alpha\sigma_\beta$ operators
containing $\sigma_z$ remain diagonal in the Nambu space after the Shiba transformation:
$\Delta=-\Delta^{*}=0$, so they do not couple to the anomalous, off-diagonal sector of the
Bogoliubov spectrum. By contrast, the operators containing $\sigma_x$ and $\sigma_y$ acquire
finite off-diagonal matrix elements $\Delta$ in the Shiba-transformed basis. 
\begin{table}[t]
\centering

\begin{tikzpicture}
    \draw[red, semithick,
        -{Stealth[length=3mm,width=2.5mm]}]
        (0,0) -- (\columnwidth,0)
        node[pos=0.97,above=2pt,anchor=south east]
        {\textbf{ Shiba}};
\end{tikzpicture}

\par\vspace{2mm}

\resizebox{\columnwidth}{!}{%
\begin{tblr}{
    colspec = {cllc},
    colsep = 4pt,
    rowsep = 5pt,
    hline{1,2,5,8,11} = {0.5pt,black},
    vline{1,3,4,5} = {0.5pt,black},
    row{1} = {font=\bfseries,halign=c},
    row{2-4} = {bg=afmcolor},
    row{5-10} = {bg=amcolor},
    cells = {valign=m},
}
\SetCell[c=2]{c} \textbf{Magnetic Bilinears}
    & & {\textbf{Shiba Transformed}\\ \textbf{Magnetic Bilinears}} & \textbf{SC} \\
\SetCell[r=3]{c} \textbf{AFM}
    & $\mathcal{O}_{zz}(k)=\zeta_z\tau_z\sigma_z$
    & $\tilde{\mathcal{O}}_{zz}(k)=\zeta_z\tau_z\sigma_0$
    & \\
    & $\mathcal{O}_{zx}(k)=\zeta_z\tau_z\sigma_x$
    & $\tilde{\mathcal{O}}_{zx}(k)=-\zeta_y\tau_0\sigma_y$
    & $\mathbf{S}$ \\
    & $\mathcal{O}_{zy}(k)=\zeta_0\tau_z\sigma_y$
    & $\tilde{\mathcal{O}}_{zy}(k)=\zeta_x\tau_0\sigma_y$
    & $\mathbf{S}$ \\
\SetCell[r=3]{c} \textbf{AM}
    & $\mathcal{O}_{0z}(k)=f_{d}(\mathbf{k})\zeta_z\tau_0\sigma_z$
    & $\tilde{\mathcal{O}}_{0z}(k)=f_{d}(\mathbf{k})\zeta_z\tau_0\sigma_0$
    & \\
    & $\mathcal{O}_{0x}(k)=f_{d}(\mathbf{k})\zeta_z\tau_0\sigma_x$
    & $\tilde{\mathcal{O}}_{0x}(k)=f_{d}(\mathbf{k})(-\zeta_y\tau_z\sigma_y)$
    & $\mathbf{S}$ \\
    & $\mathcal{O}_{0y}(k)=f_{d}(\mathbf{k})\zeta_0\tau_0\sigma_y$
    & $\tilde{\mathcal{O}}_{0y}(k)=f_{d}(\mathbf{k})\zeta_x\tau_z\sigma_y$
    & $\mathbf{S}$ \\
\SetCell[r=3]{c} \textbf{AM}
    & $\mathcal{O}_{xz}(k)=f_{d}(\mathbf{k})\zeta_z\tau_x\sigma_z$
    & $\tilde{\mathcal{O}}_{xz}(k)=f_{d}(\mathbf{k})\zeta_z\tau_x\sigma_z$
    & \\
    & $\mathcal{O}_{xx}(k)=f_{d}(\mathbf{k})\zeta_z\tau_x\sigma_x$
    & $\tilde{\mathcal{O}}_{xx}(k)=f_{d}(\mathbf{k})\zeta_y\tau_y\sigma_x$
    & $\mathbf{T}$ \\
    & $\mathcal{O}_{xy}(k)=f_{d}(\mathbf{k})\zeta_0\tau_x\sigma_y$
    & $\tilde{\mathcal{O}}_{xy}(k)=f_{d}(\mathbf{k})(-\zeta_x\tau_y\sigma_x)$
    & $\mathbf{T}$ \\
\end{tblr}%
}
\caption{A schematic summary of the action of the Shiba transformation on magnetic bilinears in the BdG formalism (AFM=antiferromagnet, AM=altermagnet). The abscissa indicates the direction of the Shiba. First column contains the magnetic bilinears. The second colums are the Shiba transformed magnetic bilinears. Last column label the superconducting pairing, namely singlet (S) or triplet (T).
    Blue rows are the components of the standard AFM N\'eel vector, while green rows are the AM channels. In the AM channels, the out-of-plane spin components remain in the normal sector with no anomalous partner. Instead, their in-plane spin components generate pairing channels absent in the AFM: a sublattice-staggered onsite singlet and an inter-sublattice \textit{d}-wave spin-triplet. The \textit{d}-wave form factor is given by $f_{d}(\mathbf{k}) = k_x^2-k_y^2$.}
\label{tab:magnetic_bilinears}
\end{table}

It is instructive to read these results against the standard AFM case.
There, the staggered longitudinal spin density maps onto a CDW, while the staggered transverse spin operators map onto the uniform singlet pairing operator $\Delta$. A single vector order parameter, AFM on one side and mixed $s$-wave superconductivity
$+$ CDW on the other.
In our notation the AFM corresponds to the $\tau_z\sigma_j$ operators (blue in Table~\ref{tab:magnetic_bilinears}). The longitudinal component $\tau_z\sigma_z$ stays {normal}, $\zeta_z\tau_z\sigma_0$ (the CDW), while
$\tau_z\sigma_x$ and $\tau_z\sigma_y$ become $-\zeta_y\tau_0\sigma_y$ and
$\zeta_x\tau_0\sigma_y$: a uniform onsite singlet whose real and imaginary parts
are $\mathrm{Re}\,\Delta$ and $\mathrm{Im}\,\Delta$.
The remaining six operators, $\tau_0\sigma_j$ and $\tau_x\sigma_j$, describe the AM sector (green in Table~\ref{tab:magnetic_bilinears}). Their $\sigma_z$ components remain {normal}
and are not partners of any pairing: $\tau_0\sigma_z\to\zeta_z\tau_0\sigma_0$
turns the spin splitting into a spin-independent potential, while $\tau_x\sigma_z$ is invariant
and keeps its spin splitting. 
For $\tau_0\sigma_{x,y}$ the pairing is again onsite, so the sublattice part is diagonal and
therefore symmetric, and the pair is a \textit{d}-wave spin singlet.
For $\tau_x\sigma_{x,y}$ the situation is qualitatively different. The operator
connects $A$ and $B$, so the pairing is no longer onsite but couples the two sublattices.
Combining the transformation sign with the $\tau_x$ of the operator yields the antisymmetric
sublattice matrix $\Delta_\tau=i\tau_y$, which can only be paired with the symmetric spin matrix
$\sigma_x$. The result is an inter-sublattice \textit{d}-wave spin-triplet. This channel has no counterpart in the AFM case, whose order parameters are all
onsite singlets, and is therefore a genuinely new feature of the altermagnetic sector.
The consequence for the order parameters is therefore twofold. In the AFM the three components
of $\mathbf N$ are rotated into a complete pseudospin multiplet with a uniform singlet.
In the AM the spin-split $\sigma_z$ part has no anomalous partner and stays in the normal
sector, whereas the in-plane parts feed a staggered singlet and a triplet channel that are
distinct from the uniform singlet of the AFM.

\textit{Symmetry analysis in BdG picture}---We aim to construct symmetry representations in the Shiba-dual space. We consider symmetry transformation $g$ acting on the Nambu spinor $\tilde \psi_k$. 
The symmetry representation in the doubled Nambu space takes the block-diagonal form $ D(g)= \text{diag}\{d(g), d^*(g)\}$.
The complex conjugation of the representation in the hole sector $d^{*}$ affect the representations with complex matrices.

The crystalline symmetries transformations
act as the real matrices $\tau_0\sigma_0$ and  $i\tau_x\sigma_y$, i.e., they remain invariant under complex conjugation $D(E||M_x) = \zeta_0\tau_0\sigma_0$, $D(2_{\perp}||4_z) = i\zeta_0\tau_x\sigma_y$. However, the continuous SO(2) spin-rotation, generated by $U(R_{\phi}) = e^{-i\phi\sigma_z/2}$, has complex entries. In the hole sector, the complex conjugation the flips the phase sign $d^*(R_{\phi}||E)=\tau_0e^{i\phi\sigma_z/2}$
Therefore, the spin-rotation representation in the BdG picture is given by $D(R_{\phi}) = e^{-i\phi \zeta_z\tau_0\sigma_z/2}$.

The Shiba transformation is a unitary operator in the BdG picture. In the basis $\tilde \psi_k$, the operator is given by
\begin{equation}
   S = \tfrac{\sigma_0+\sigma_z}{2} + \zeta_x \tfrac{\sigma_0 - \sigma_z}{2}\tau_z,
\end{equation}
where $\frac{\sigma_0 \pm \sigma_z}{2}$ are spin-projection operators.
Under the Shiba transformation, any symmetry representation $D(g)$ maps to its dual form $D_S(g) = S^{\dagger}D(g)S$. 

By conjugating the original symmetry operators with $S$, we obtain a symmetry mapping between the original and dual spaces:
(i) the discrete altermagnetic symmetry $(2_{\perp}||4_z)$ maps to $D_S(2_{\perp}||4_z) = S^{\dagger}(i\zeta_0\tau_x\sigma_y)S = -i\zeta_x\tau_y\sigma_x$.
(ii) The continuous SO(2) spin-rotational symmetry transforms as $D_S(R_{\phi}) = S^{\dagger} \left( e^{-i\phi \zeta_z\tau_0\sigma_z/2} \right) S = e^{-i\phi \zeta_z/2}\tau_0\sigma_0$. 
(iii) The global U(1) charge conservation symmetry of the original altermagnetic model, represented by $D(u_{\theta}) = e^{i\theta\zeta_z}\tau_0\sigma_0$, transforms to $D_S(u_{\theta}) = S^{\dagger} \left( e^{i\theta\zeta_z}\tau_0\sigma_0 \right) S = e^{i\theta\zeta_z\tau_0\sigma_z}$.
The last two points demonstrate the duality, as the continuous U(1) charge symmetry maps exactly to the continuous U(1) spin-$z$ symmetry in the dual space, and vice versa.

Finally, the BdG model has particle-hole symmetry represented as $\mathcal{C} = \zeta_x\mathcal{K}$. This operator anti-commutes with the BdG Hamiltonian, i.e., $\{\mathcal{H}_k, \mathcal{C}\}=0$ [see Appendix~\ref{appendix_ph_symmetry}].
The Shiba transformation operator $S$ is a real matrix, and it commutes with the $\zeta_x$. Therefore, it commutes with $\mathcal{C}$, and the dual space has the same particle-hole symmetry representation $\mathcal{C}_S=\zeta_x\mathcal{K}$.

All symmetry elements apply restrictions on symmetric terms in the dual space. Using bilinear classification in Shiba dual space~\cite{7zl4-35wd,PhysRevB.111.144508,zylh-rqxl} [see Appendix~\ref{appendix_bilinear_classification}], one can infer, that the obtained bilinears in Table~\ref{tab:magnetic_bilinears}  are indeed invariant.

\textit{Effect of spin-orbit coupling}---Our model has a set of spin-polarized Dirac points (DPs) at mirror planes $(E||M_x)$ and $(E||M_y)$. The spin-polarized degeneracies are the signature of the secondary $d$-wave order, their alternating spin polarization and energy structure reflect the $(2_{\perp}||4_z)$ symmetry. The DPs are protected by space-time inversion symmetry $(\mathcal{T}2_{\perp}||2_z)$ and the mirror symmetries~\cite{Parshukov2025Crossings, Del_Re_PRR_2025,PhysRevLett.134.096703}. 
However, in a system with finite spin-orbit coupling (SOC), the magnetic order is aligned with a crystalline axis, and the spin-point group is reduced to magnetic point group. If magnetic order is along the $z$ axis, the magnetic point group is $4'm'm$.  Two operations generate the group, i.e., the four-fold rotation followed by time-reversal $(\mathcal{T}4_z||4_z)$ and mirror reflection followed by time-reversal $(\mathcal{T}2_x||M_x)$. We consider the SOC term $m_z\sin \tfrac{k_x}{2} \sin \tfrac{k_y}{2} \zeta_0 \sigma_z\tau_y$, that break mirrors $M_x, M_y$ and space-time inversion symmetries, but preserves the spin quantum number along $z$ axis.
Here, we already express it in BdG picture.
The term opens a gap and has opposite signs at the two DPs with the same spin. The gapped state is 
characterized by a finite spin Chern number $|C_S| = 2$ in each particle/hole sector. Finite SOC preserves the hierarchy of the N\'eel and secondary $d$-wave orders while opening a topological gap.
The dual SOC term is written as $m_z\sin \tfrac{k_x}{2} \sin \tfrac{k_y}{2}
    \zeta_0\sigma_0\tau_y.$
Under Shiba transformation, the SO(2) spin-rotational symmetry transforms into dual charge conservation. On the other hand, the initial U(1) charge conservation becomes dual spin-rotational symmetry [see previous section]. Therefore, after the transformation, the spin-Chern number in a particle sector translates into a particle-hole Chern number, restricted to dual spin-up states. 

If the order is in-plane, along a crystalline axis $x/y$ or diagonal $xy/x\overline{y}$, the symmetry group is lowered to $mm'2'$. In this case, the space-time inversion symmetry $(\mathcal{T}2_z||2_z)$ persists, and it protects the DPs. For the N\'eel order along the $x$ direction, the leading-order SOC term is $m_x\zeta_z\sigma_x\tau_0$. It creates an effective magnetic field, shifting the DPs, such that the degeneracies with opposite spin have different energies. The SOC induces a perturbative ferromagnetic component on top of the staggered N\'eel and secondary $d$-wave structures. The Shiba dual term takes the form $-m_x\zeta_y\sigma_y\tau_z$. It corresponds to the onsite singlet pairing potential with opposite signs at two sublattices. The superconductor has topological degeneracies~\cite{Sato_2017, Matsuura_2013}.
\begin{figure}
    \centering
    \includegraphics[width=\linewidth]{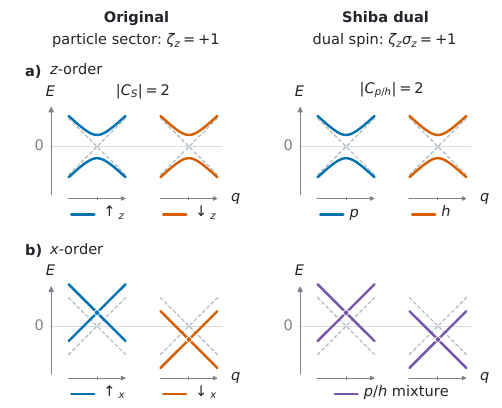}
    \caption{Schematic local spectra of spin-polarized Dirac points under
    spin-orbit coupling (SOC) and the Shiba transformation $S$.
    The left column shows the original particle sector, $\zeta_z=+1$;
    the right column shows its image in the dual spin sector
    $\zeta_z\sigma_z=+1$.
    (a) For $z$ order, SOC opens gaps. The original spin labels become particle/hole labels
    in the dual sector. The spin-Chern characterization maps to its
    particle-hole counterpart.
    (b) For $x$ order, the Dirac points shift by $\pm m_x$.
    The dual term is an onsite singlet pairing with, red bands denote particle-hole mixtures,
    and the degeneracies remain.}
    \label{fig:SOC}
\end{figure}

\textit{Conclusions and Outlook}---We have shown, through spin-point-group symmetry analysis and the Shiba mapping, how spontaneous symmetry breaking in charge and pairing channels generates a hierarchy of coexisting orders with distinct spatial symmetries. In the model studied here, uniform $s$-wave superconductivity supports a secondary $d$-wave pair-density wave, while charge density wave order is accompanied by secondary charge multipoles.
These ordered phases also exhibit distinct responses to the considered spin-orbit coupling: Dirac crossings develop topological gaps in the charge-density-wave phase, whereas they shift without opening a gap in the superconducting phase with coexisting pair-density-wave order. The gapped topological CDW phase supports helical boundary states~\cite{PhysRevLett.95.226801}. The superconducting phase hosts flat boundary modes connecting the projections of the shifted Dirac points~\cite{PhysRevLett.89.077002, PhysRevB.84.060504, Matsuura_2013}.

The unconventional charge order and modulated superconductivity observed in cuprates, iron-based superconductors, UTe$_2$, NbSe$_2$, and kagome compounds provide a broader motivation for exploring such hierarchies \cite{ Fujita2014DensityWave, Kong2025PairModulation,Du2020PDW, Gu2023PDW,Liu2021PDW,Chen2021PDW,Deng2024PDW}.
Since the attractive Hubbard model can be emulated in ultracold atoms in optical lattices~\cite{Mitra2018Attractive,Zhu2026Attractive3D}, the altermagnetic hierarchy of structured condensates predicted here may be directly accessible to quantum simulation, offering a controlled setting to explore how secondary orders emerge from an $s$-wave parent. 
Beyond the present model, our results suggest that the hierarchy of orders is not a peculiarity of magnetism. The symmetry principles behind altermagnetism carry over to charge and pairing, where secondary orders of distinct spatial symmetry emerge without being independently favoured, opening the way to the search for materials with these unconventional, hierarchical pairing states.
An appealing next step is to ask how this hierarchy shapes the collective response of the ordered state. Extending the mapping to generalized susceptibilities~\cite{meixner2026degeneraciesdensitymagneticpairing} could provide a dictionary between magnetic fluctuations and coupled charge and pairing responses. This would allow us to investigate how fluctuations in one channel excite another, and whether collective modes of itinerant magnets acquire counterparts in charge-ordered phases and superconductors.

\textit{Acknowledgements}--- L.Z., G.S. and L.D.R. gratefully acknowledge financial support by the Deutsche Forschungsgemeinschaft (DFG) through the Würzburg-Dresden Cluster of Excellence ctd.qmat (EXC 2147, Project ID 390858490). K.P. thanks 
Grgur~Palle and Rafael~M.~Fernandes  for useful discussions. K.P. acknowledges the use of GPT-6 (OpenAI) and Gemini 4 (Google) for language polishing. The authors reviewed and verified all resulting text. K.P. and A.P.S. were funded by the Deutsche Forschungsgemeinschaft (DFG, German Research Foundation) – TRR 360 – 492547816.

\bibliography{bib_arxiv}

\clearpage      
\onecolumngrid
\appendix
\setcounter{secnumdepth}{2}
\section{Diagonalization of the Altermagnetic Hamiltonian}
Diagonalizing the mean-field model Hamiltonian:
\begin{equation}
    H_{k\sigma} = 
    \begin{pmatrix}
    F_A(k)+ \Delta\sigma & -t f(k) \\
    -t f^{*}(k) &  F_B(k)- \Delta\sigma 
    \end{pmatrix}
    \label{eq:1}
\end{equation}

where $\sigma=\pm1$ is the spin, 
$f(k)=-2t\cos[(kx + ky)/2]-2t\cos[(kx - ky)/2]$ being the n.n., $F_A(k) = -2t^{'} [1 + (-1)^{a} \delta] \cos(kx)  -2t^{'} [1-(-1)^{a} \delta] \cos(ky)$ and $\Delta=U m/2$ is the Hartree term coming from the interaction, with $m$ being the staggered magnetization, yelds to eigenvalues:
\begin{equation}
    \lambda_{\pm}= \frac{(F_A+F_B)}{2} \pm \sqrt{\bigg(\frac{(F_A-F_B)}{2} + \Delta\sigma\bigg)^{2} + t^{2}|f|^{2}}. 
\end{equation}
The corresponding eigenvectors are:
\begin{equation}
u_{+} = \frac{tf}{\sqrt{t^{2}|f|^{2}+|F_{A}+\Delta\sigma-\lambda|^{2}}}
\end{equation}
\begin{equation}
      v_{+} = \frac{F_{A}+\Delta\sigma-\lambda}{\sqrt{t^{2}|f|^{2}+|F_{A}+\Delta\sigma-\lambda|^{2}}} 
\end{equation}
\begin{equation}
u_{-} = \frac{F_{B}-\Delta\sigma-\lambda}{\sqrt{t^{2}|f|^{2}+|F_{B}-\Delta\sigma-\lambda|^{2}}}
\end{equation}
\begin{equation}
      v_{-} = \frac{tf^{*}}{\sqrt{t^{2}|f|^{2}+|F_{B}-\Delta\sigma-\lambda|^{2}}} 
\end{equation}

The three symmetry-allowed magnetic bilinears identified in the main text take the form:
\begin{align}
\psi^{\dagger}_{k}\mathcal{O}_{0z}\psi_k &= \sum_{\sigma} \sigma \ ( c^{\dagger}_{Ak\sigma}c_{Ak\sigma} + c^{\dagger}_{Bk\sigma}c_{Bk\sigma} ), 
\label{eq:invariants_tau0sigmaz}
\\
\psi^{\dagger}_{k}\mathcal{O}_{zz}\psi_k &=  \sum_{\sigma} \sigma \ ( c^{\dagger}_{Ak\sigma}c_{Ak\sigma} - c^{\dagger}_{Bk\sigma}c_{Bk\sigma} ),
\label{eq:invariants_tauzsigmaz}
\\
\psi^{\dagger}_{k}\mathcal{O}_{xz}\psi_k &=  \sum_{\sigma} \sigma \ ( c^{\dagger}_{Ak\sigma}c_{Bk\sigma} + c^{\dagger}_{Bk\sigma}c_{Ak\sigma} ).
\label{eq:invariants_tauxsigmaz}
\end{align}
Their mean value in the basis of the model Hamiltonian of Eq. [\ref{eq:1}]($\ket{+}=(u_{+},v_{+})$, $\ket{-}=(u_{-},v_{-})$) take the form:

\begin{align}
\langle\mathcal{O}_{0z}\rangle &= \sum_{\sigma} \sigma \ [n_F(\lambda_+)+n_F(\lambda_-)]
\\
\langle\mathcal{O}_{zz}\rangle &=  \sum_{\sigma} \sigma \ [n_F(\lambda_+)(|u_+|^{2}-|v_+|^{2})\notag\\
&\qquad\qquad 
+n_F(\lambda_-)(|u_-|^{2}-|v_-|^{2})]
\\
\langle\mathcal{O}_{xz}\rangle &= 2\sum_\sigma \sigma\Big[n_F(\lambda_+)\operatorname{Re}(u_+^*v_+) \notag\\
&\qquad\qquad +n_F(\lambda_-)\operatorname{Re}(u_-^*v_-)\Big]
\end{align}

where $n_{F}(\lambda_{\pm})$ is the Fermi distribution.

The Hamiltonian in Eq. [\ref{eq:hamiltonian}] under the Shiba transform reads:

\begin{equation}
\begin{split}
H = & \sum_{ij} t^{n.n.}_{ij} (c^{\dagger}_{i\uparrow}c_{j\uparrow}+c^{\dagger}_{j\downarrow}c_{i\downarrow})
+ \sum_{ij} t^{n.n.n.}_{ij}  (c^{\dagger}_{i\uparrow}c_{j\uparrow}+1-c^{\dagger}_{j\downarrow}c_{i\downarrow}) - U \sum_{i} \Big(n_{i\uparrow}-\tfrac{1}{2} \Big)\Big(n_{i\downarrow}-\tfrac{1}{2} \Big).
\label{eq:Shiba_hamiltonian}
\end{split}
\end{equation}

\section{Spin-point group irreducible co-representations}

In this section, we describe the structure of the irreducible corepresentations (coreps) for the spin-point group $\mathbf{b}^\infty \times {}^{\bar{1}} 4^1 m^{\bar{1}} m$, as presented in Table~\ref{tab:irreps}.
\begin{table}[h]
 \fontsize{9}{14}\selectfont
    \centering
    \begin{tabular}{|c|HccHccHHHHH|} 
\hline 
 &$\Gamma_n$&$(R_{\phi}||E)$&$(R_{\phi}||M_y)$&$(R_{\phi}||IC2z$&$(2_{\perp}R_{\phi}||4_z)$&$(R_{\phi}\mathcal{T}2_{\perp}||E)$& sublattice&spin&momentum&orbital&product\\ 
 \hline 
$\text{A}^{\text{1}}_{+}$&$\Gamma_1$ & $\left(
\begin{array}{c}
 1 \\
\end{array}
\right)$ & $\left(
\begin{array}{c}
 1 \\
\end{array}
\right)$ & $\left(
\begin{array}{c}
 1 \\
\end{array}
\right)$ & $\left(
\begin{array}{c}
 1 \\
\end{array}
\right)$ & $\left(
\begin{array}{c}
 1 \\
\end{array}
\right)$ & $\tau_0, \tau_x$ & $\sigma_0$ & 1 & $s, d_{z^2}$ & \\ 
 \hline 
$\text{A}^{\text{1}}_{-}$ &$\Gamma_2$& $\left(
\begin{array}{c}
 1 \\
\end{array}
\right)$ & $\left(
\begin{array}{c}
 1 \\
\end{array}
\right)$ & $\left(
\begin{array}{c}
 1 \\
\end{array}
\right)$ & $\left(
\begin{array}{c}
 -1 \\
\end{array}
\right)$ & $\left(
\begin{array}{c}
 1 \\
\end{array}
\right)$ & $\tau_z, i\tau_y$ &$\sigma_z$ &$k_x^2 -k_y^2$ & $d_{x^2-y^2}$ &\\ 
 \hline 
$\text{A}^{\text{2}}_{-}$ &$\Gamma_3$& $\left(
\begin{array}{c}
 1 \\
\end{array}
\right)$ & $\left(
\begin{array}{c}
 -1 \\
\end{array}
\right)$ & $\left(
\begin{array}{c}
 -1 \\
\end{array}
\right)$ & $\left(
\begin{array}{c}
 -1 \\
\end{array}
\right)$ & $\left(
\begin{array}{c}
 1 \\
\end{array}
\right)$ & &&$k_xk_y$ & $d_{xy}$&\\ 
 \hline 
 $\text{A}^{\text{2}}_{+}$&$\Gamma_4$ & $\left(
\begin{array}{c}
 1 \\
\end{array}
\right)$ & $\left(
\begin{array}{c}
 -1 \\
\end{array}
\right)$ & $\left(
\begin{array}{c}
 -1 \\
\end{array}
\right)$ & $\left(
\begin{array}{c}
 1 \\
\end{array}
\right)$ & $\left(
\begin{array}{c}
 1 \\
\end{array}
\right)$ & &&$k_xk_y(k_x^2-k_y^2)$ & &$\text{A}^{\text{1u}}_{-}\otimes \text{A}^{\text{1}}_{-}$\\ 
 \hline 
$\text{B}^{\text{2}}_{0}\text{B}^{\text{1}}_{0}$&$\Gamma_9$ & $\left(
\begin{array}{cc}
 1 & 0 \\
 0 & 1 \\
\end{array}
\right)$ & $\left(
\begin{array}{cc}
 -1 & 0 \\
 0 & 1 \\
\end{array}
\right)$ & $\left(
\begin{array}{cc}
 -1 & 0 \\
 0 & -1 \\
\end{array}
\right)$ & $\left(
\begin{array}{cc}
 0 & -1 \\
 1 & 0 \\
\end{array}
\right)$ & $\left(
\begin{array}{cc}
 1 & 0 \\
 0 & 1 \\
\end{array}
\right)$ &&&$\{k_x,k_y\}$&$\makecell{\{p_x,p_y\}, \\ \{d_{xz}, d_{yz} \}}$&\\ 
 \hline 
$\text{A}^{\text{1}}_{\nu}\text{A}^{\text{1}}_{-\nu}$ &$\Gamma_{11}$& $\left(
\begin{array}{cc}
 e^{i \nu  \phi } & 0 \\
 0 & e^{-i \nu  \phi } \\
\end{array}
\right)$ & $\left(
\begin{array}{cc}
 e^{i \nu  \phi } & 0 \\
 0 & e^{-i \nu  \phi } \\
\end{array}
\right)$ & $\left(
\begin{array}{cc}
 e^{i \nu  \phi } & 0 \\
 0 & e^{-i \nu  \phi } \\
\end{array}
\right)$ & $\left(
\begin{array}{cc}
 0 & e^{-i \nu  \phi } \\
 e^{i \nu  \phi } & 0 \\
\end{array}
\right)$ & $\left(
\begin{array}{cc}
 e^{i \nu  \phi } & 0 \\
 0 & e^{-i \nu  \phi } \\
\end{array}
\right)$ & &$\{\sigma_x, \sigma_y\}$& &&\\ 
 \hline 
$\text{A}^{\text{2}}_{\nu}\text{A}^{\text{2}}_{-\nu}$ &$\Gamma_{12}$& $\left(
\begin{array}{cc}
 e^{i \nu  \phi } & 0 \\
 0 & e^{-i \nu  \phi } \\
\end{array}
\right)$ & $\left(
\begin{array}{cc}
 -e^{i \nu  \phi } & 0 \\
 0 & -e^{-i \nu  \phi } \\
\end{array}
\right)$ & $\left(
\begin{array}{cc}
 -e^{i \nu  \phi } & 0 \\
 0 & -e^{-i \nu  \phi } \\
\end{array}
\right)$ & $\left(
\begin{array}{cc}
 0 & e^{-i \nu  \phi } \\
 e^{i \nu  \phi } & 0 \\
\end{array}
\right)$ & $\left(
\begin{array}{cc}
 e^{i \nu  \phi } & 0 \\
 0 & e^{-i \nu  \phi } \\
\end{array}
\right)$ &&&&& $\text{A}^{\text{1}}_{\nu}\text{A}^{\text{1}}_{-\nu} \otimes \text{A}^{\text{2}}_{+}$ or $\text{A}^{\text{1}}_{\nu}\text{A}^{\text{1}}_{-\nu} \otimes \text{A}^{\text{2}}_{-}$\\ 
 \hline 
$\text{B}^{\text{2}}_{\mu}\text{B}^{\text{1}}_{-\mu}$ &$\Gamma_{15}$& $\left(
\begin{array}{cc}
 e^{i \mu  \phi } & 0 \\
 0 & e^{-i \mu  \phi } \\
\end{array}
\right)$ & $\left(
\begin{array}{cc}
 -e^{i \mu  \phi } & 0 \\
 0 & e^{-i \mu  \phi } \\
\end{array}
\right)$ & $\left(
\begin{array}{cc}
 -e^{i \mu  \phi } & 0 \\
 0 & -e^{-i \mu  \phi } \\
\end{array}
\right)$ & $\left(
\begin{array}{cc}
 0 & -e^{-i \mu  \phi } \\
 e^{i \mu  \phi } & 0 \\
\end{array}
\right)$ & $\left(
\begin{array}{cc}
 e^{i \mu  \phi } & 0 \\
 0 & e^{-i \mu  \phi } \\
\end{array}
\right)$  &&&&&$\text{B}^{\text{2}}_{0}\text{B}^{\text{1}}_{0}\otimes\text{A}^{\text{1}}_{\nu}\text{A}^{\text{1}}_{-\nu} \to \text{B}^{\text{2}}_{\nu}\text{B}^{\text{1}}_{-\nu} \oplus (\text{B}^{\text{2}}_{\nu}\text{B}^{\text{1}}_{-\nu})^*$\\ 
\hline
\end{tabular}
    \caption{$\mathbf{b}^{\infty} \times {}^{\bar{1}}4 {}^1m {}^{\bar{1}}m$ irreducible representations.}
    \label{tab:irreps}
\end{table}

The symmetry operations of the group are expressed in the form $(s || g)$, where $s$ acts strictly on the spin degrees of freedom and $g$ acts on the spatial lattice. The generating elements are
\begin{itemize}
    \item $(R_\phi || E)$: A continuous SO(2) spin rotation by an angle $\phi$ about the magnetic $z$-axis, combined with the spatial identity $E$.
    \item $(R_\phi || M_y)$: Spin rotation $R_\phi$ combined with a spatial mirror reflection $M_y$.
    \item $(2_\perp R_\phi || 4_z)$: A spin rotation $R_\phi$ followed by a spin flip $2_\perp$ (a $\pi$ rotation about an axis perpendicular to $z$), combined with a four-fold spatial rotation $4_z$. The spin-flip $2_\perp$ operator forces this symmetry to map spin-up states to spin-down states.
    \item $(R_\phi \mathcal{T} 2_\perp || E)$: The anti-unitary symmetry. It combines a spin rotation $R_\phi$, time-reversal $\mathcal{T}$, and a spin flip $2_\perp$ with the spatial identity.
\end{itemize}

The rows of the table classify the irreducible coreps. The coreps are divided into one-dimensional (1D) and two-dimensional (2D) representations
\begin{itemize}
    \item 1D Coreps $\text{A}^1_+$, $\text{A}^1_-$, $\text{A}^2_-$ and $\text{A}^2_+$: These representations describe states that are invariant under the continuous SO(2) spin rotation, i.e., they carry zero spin angular momentum along the $z$-axis ($S_z=0$). The matrices are simple $\pm 1$ values, indicating whether the function is even or odd under the corresponding crystalline symmetry operations.
    \item 2D Corep $\text{B}_0^2 \text{B}_0^1$: A two-dimensional representation that carries zero spin angular momentum.
    \item 2D Coreps with finite spin numbers $\text{A}_\nu^1 \text{A}_{-\nu}^1$, $\text{A}_\nu^2 \text{A}_{-\nu}^2$ and $\text{B}_\mu^2 \text{B}_{-\mu}^1$: These are the features of spin-point groups with continuous SO(2) symmetry. They are characterized by half-integer spin angular momentum quantum numbers $\nu>0$ and $\mu>0$. In the chosen basis, the purely spin-rotational elements [e.g., $(R_\phi || E)$], act as diagonal matrices with phase factors $e^{i\nu\phi}$ and $e^{-i\nu\phi}$, representing the independent phase winding of the spin-up ($+\nu$) and spin-down ($-\nu$) basis functions. Under operations containing the spin-flip $2_\perp$ [such as $(2_\perp R_\phi || 4_z)$], the matrices are strictly off-diagonal. This represents the physical constraint of altermagnetism, such that the spin-flip symmetry relates the spin-up states to the spin-down states. At the same time, the basis states have distinct $k$-dependence, related by $4_z$ rotation.
\end{itemize}

\section{Bilinear classification}\label{appendix_bilinear_classification}
The model discussed in this work exhibits symmetries of the altermagnetic spin-point group $\mathbf{b}^{\infty} \times {}^{\bar{1}}4 {}^1m {}^{\bar{1}}m$. Collinear magnetic order is described by the subgroup $\mathbf{b}^{\infty} = \text{SO(2)} + (\mathcal{T}2_{\perp}||E) \text{SO(2)}$, where SO(2) is the spin rotational symmetry group about the quantization axis represented as $(R_{\phi}||E)$. The notation $(R_{s}||R_r)$ separates spin and spatial transformations. The operation $(\mathcal{T}2_{\perp}||E)$ is an antiunitary symmetry that combines time-reversal with the two-fold spin rotation about an axis perpendicular to the order direction. The crystalline symmetries are generated by the four-fold rotation followed by a spin flip $(2_{\perp}||4_z)$ and a spin-preserving mirror reflection $(E||M_x)$.
Generally, we can decompose the crystalline symmetries into a site-symmetry subgroup 
\begin{equation}
    X = \{ (E||E), (E||M_x), (E||M_y), (E||2_z)\},
\end{equation}
that leaves magnetic sites invariant, and the set 
\begin{equation}
    X' = \{ (2_{\perp}||4_z), (2_{\perp}||4_z^{-1}), (2_{\perp}||M_{xy}), (2_{\perp}||M_{x\bar{y}})\},
\end{equation}
that relates sites with opposite magnetic moments.

A symmetry operation $g$ acting on electronic degrees of freedom takes the form 
\begin{equation}\label{symetry_transform_c}
    c_{m\sigma} \to W(g)_{mm'}U(g)_{\sigma\sigma'}c_{m'\sigma'},
\end{equation}
where $c_{m\sigma}$ is an annihilation operator of an electron at site $m$ with spin $\sigma$. Matrices $W(g)$ and $U(g)$ are the transformations of the sublattice and spin degrees of freedom. In particular, we consider the vector of anihilation operators $\psi_k = (c_{kA\uparrow}, c_{kA\downarrow},c_{kB\uparrow},c_{kB\downarrow})^T$. For instance, the operation $(2_{\perp}||4_z) \in X'$ flips the spin and exchanges magnetic sublattices A and B in our model. The transformation takes the form
\begin{equation}
    d(2_{\perp}||4_z) = 
    W(2_{\perp}||4_z) \otimes U(2_{\perp}||4_z) = i\tau_x\sigma_y  , 
\end{equation}
and momentum $(k_x, k_y)$ transfers to $(-k_y, k_x)$ under the four-fold rotation. We use $\sigma$ and $\tau$ for the spin and sublattice degrees of freedom respectively. The other generators have the following representations
\begin{align}
    d(E||M_x) &= \tau_0\sigma_0, \qquad d(2_{\perp}||4_z) = i\tau_x\sigma_y,\\
    d(R_{\phi}||E) &= \tau_0e^{-i\phi\sigma_z/2}, \qquad d(\mathcal{T}2_{\perp}||E) = \tau_0\sigma_0 \mathcal{K},
\end{align}
All operations from $X'$ have their representation in the form $\pm i\tau_x\sigma_y$ as they flip the spin and exchange magnetic sites. On the other hand, all $X$ operations are represented by $\pm \tau_0\sigma_0$. In both cases, there is also a transformation of a momentum $(k_x, k_y)$. The SO(2) spin-rotations and antiunitary transformation take the form $d(R_{\phi}||E) = \tau_0e^{-i\phi\sigma_z/2}$ and $d(\mathcal{T}2_{\perp}||E) = \tau_0\sigma_0 \mathcal{K}$, respectively. Here, $\mathbf{k} \to -\mathbf{k}$ for the antiunitary operation and
$\mathcal{K}$ is the complex conjugation.

We classify bilinears
\begin{equation}
    O(k) =  f(k)\psi_k^{\dagger}\tau_{\alpha}\sigma_{\beta}\psi_k= \psi_k^{\dagger}\mathcal{O}_{\alpha\beta }(k)\psi_k.
\end{equation}
We define $\mathcal{O}_{\alpha\beta}(k) = f(k)\mathcal{O}_{\alpha\beta}$, where $\mathcal{O}_{\alpha\beta}$ is a direct product of Pauli matrices. 
Under the operation $g$ the $\mathcal{O}_{\alpha\beta}(k)$ matrix transforms as
\begin{equation}
    \mathcal{O}(k) \to (W \otimes U )^{\dagger} \mathcal{O}(g^{-1}k) (W \otimes U).
\end{equation}

Here we list tables for classification of bilinears according to a group irreducible co-representations.
In Table~\ref{tab:bilinear}, we present the symmetry classification of the particle-hole bilinears under the irreducible co-representations (coreps) of the spin-point group $\mathbf{b}^\infty \times {}^{\bar{1}} 4^1 m^{\bar{1}} m$. This classification acts as a dictionary, providing a systematic method for constructing symmetry-allowed terms.
\begin{table}[h]
 \fontsize{9}{14}\selectfont
    \centering
    \begin{tabular}{|cHHHHHH|c|c|c|cH|} 
\hline 
 &$\Gamma_n$&$R_{\phi}$$||$Ee&$R_{\phi}$$||$IC2y&$R_{\phi}$$||$IC2z&$2_{\perp}R_{\phi}||$C4z&$R_{\phi}\mathcal{T}2_{\perp}$$||$Ee& sublattice&spin&momentum&orbital&product\\ 
 \hline 
$\text{A}^{\text{1}}_{+}$&$\Gamma_1$ & $\left(
\begin{array}{c}
 1 \\
\end{array}
\right)$ & $\left(
\begin{array}{c}
 1 \\
\end{array}
\right)$ & $\left(
\begin{array}{c}
 1 \\
\end{array}
\right)$ & $\left(
\begin{array}{c}
 1 \\
\end{array}
\right)$ & $\left(
\begin{array}{c}
 1 \\
\end{array}
\right)$ & $\tau_0, \tau_x$ & $\sigma_0$ & 1 & $s, d_{z^2}$ & \\ 
 \hline 
$\text{A}^{\text{1}}_{-}$ &$\Gamma_2$& $\left(
\begin{array}{c}
 1 \\
\end{array}
\right)$ & $\left(
\begin{array}{c}
 1 \\
\end{array}
\right)$ & $\left(
\begin{array}{c}
 1 \\
\end{array}
\right)$ & $\left(
\begin{array}{c}
 -1 \\
\end{array}
\right)$ & $\left(
\begin{array}{c}
 1 \\
\end{array}
\right)$ & $\tau_z, i\tau_y$ &$\sigma_z$ &$k_x^2 -k_y^2$ & $d_{x^2-y^2}$ &\\ 
 \hline 
$\text{A}^{\text{2}}_{-}$ &$\Gamma_3$& $\left(
\begin{array}{c}
 1 \\
\end{array}
\right)$ & $\left(
\begin{array}{c}
 -1 \\
\end{array}
\right)$ & $\left(
\begin{array}{c}
 -1 \\
\end{array}
\right)$ & $\left(
\begin{array}{c}
 -1 \\
\end{array}
\right)$ & $\left(
\begin{array}{c}
 1 \\
\end{array}
\right)$ & &&$k_xk_y$ & $d_{xy}$&\\ 
 \hline 
 $\text{A}^{\text{2}}_{+}$&$\Gamma_4$ & $\left(
\begin{array}{c}
 1 \\
\end{array}
\right)$ & $\left(
\begin{array}{c}
 -1 \\
\end{array}
\right)$ & $\left(
\begin{array}{c}
 -1 \\
\end{array}
\right)$ & $\left(
\begin{array}{c}
 1 \\
\end{array}
\right)$ & $\left(
\begin{array}{c}
 1 \\
\end{array}
\right)$ & &&$k_xk_y(k_x^2-k_y^2)$ & &$\text{A}^{\text{1u}}_{-}\otimes \text{A}^{\text{1}}_{-}$\\ 
 \hline 
$\text{B}^{\text{2}}_{0}\text{B}^{\text{1}}_{0}$&$\Gamma_9$ & $\left(
\begin{array}{cc}
 1 & 0 \\
 0 & 1 \\
\end{array}
\right)$ & $\left(
\begin{array}{cc}
 -1 & 0 \\
 0 & 1 \\
\end{array}
\right)$ & $\left(
\begin{array}{cc}
 -1 & 0 \\
 0 & -1 \\
\end{array}
\right)$ & $\left(
\begin{array}{cc}
 0 & -1 \\
 1 & 0 \\
\end{array}
\right)$ & $\left(
\begin{array}{cc}
 1 & 0 \\
 0 & 1 \\
\end{array}
\right)$ &&&$\{k_x,k_y\}$&$\makecell{\{p_x,p_y\}, \\ \{d_{xz}, d_{yz} \}}$&\\ 
 \hline 
$\text{A}^{\text{1}}_{\nu}\text{A}^{\text{1}}_{-\nu}$ &$\Gamma_{11}$& $\left(
\begin{array}{cc}
 e^{i \nu  \phi } & 0 \\
 0 & e^{-i \nu  \phi } \\
\end{array}
\right)$ & $\left(
\begin{array}{cc}
 e^{i \nu  \phi } & 0 \\
 0 & e^{-i \nu  \phi } \\
\end{array}
\right)$ & $\left(
\begin{array}{cc}
 e^{i \nu  \phi } & 0 \\
 0 & e^{-i \nu  \phi } \\
\end{array}
\right)$ & $\left(
\begin{array}{cc}
 0 & e^{-i \nu  \phi } \\
 e^{i \nu  \phi } & 0 \\
\end{array}
\right)$ & $\left(
\begin{array}{cc}
 e^{i \nu  \phi } & 0 \\
 0 & e^{-i \nu  \phi } \\
\end{array}
\right)$ & &$\{\sigma_x, \sigma_y\}$& &&\\ 
 \hline 
$\text{A}^{\text{2}}_{\nu}\text{A}^{\text{2}}_{-\nu}$ &$\Gamma_{12}$& $\left(
\begin{array}{cc}
 e^{i \nu  \phi } & 0 \\
 0 & e^{-i \nu  \phi } \\
\end{array}
\right)$ & $\left(
\begin{array}{cc}
 -e^{i \nu  \phi } & 0 \\
 0 & -e^{-i \nu  \phi } \\
\end{array}
\right)$ & $\left(
\begin{array}{cc}
 -e^{i \nu  \phi } & 0 \\
 0 & -e^{-i \nu  \phi } \\
\end{array}
\right)$ & $\left(
\begin{array}{cc}
 0 & e^{-i \nu  \phi } \\
 e^{i \nu  \phi } & 0 \\
\end{array}
\right)$ & $\left(
\begin{array}{cc}
 e^{i \nu  \phi } & 0 \\
 0 & e^{-i \nu  \phi } \\
\end{array}
\right)$ &&&&& $\text{A}^{\text{1}}_{\nu}\text{A}^{\text{1}}_{-\nu} \otimes \text{A}^{\text{2}}_{+}$ or $\text{A}^{\text{1}}_{\nu}\text{A}^{\text{1}}_{-\nu} \otimes \text{A}^{\text{2}}_{-}$\\ 
 \hline 
$\text{B}^{\text{2}}_{\mu}\text{B}^{\text{1}}_{-\mu}$ &$\Gamma_{15}$& $\left(
\begin{array}{cc}
 e^{i \mu  \phi } & 0 \\
 0 & e^{-i \mu  \phi } \\
\end{array}
\right)$ & $\left(
\begin{array}{cc}
 -e^{i \mu  \phi } & 0 \\
 0 & e^{-i \mu  \phi } \\
\end{array}
\right)$ & $\left(
\begin{array}{cc}
 -e^{i \mu  \phi } & 0 \\
 0 & -e^{-i \mu  \phi } \\
\end{array}
\right)$ & $\left(
\begin{array}{cc}
 0 & -e^{-i \mu  \phi } \\
 e^{i \mu  \phi } & 0 \\
\end{array}
\right)$ & $\left(
\begin{array}{cc}
 e^{i \mu  \phi } & 0 \\
 0 & e^{-i \mu  \phi } \\
\end{array}
\right)$  &&&&&$\text{B}^{\text{2}}_{0}\text{B}^{\text{1}}_{0}\otimes\text{A}^{\text{1}}_{\nu}\text{A}^{\text{1}}_{-\nu} \to \text{B}^{\text{2}}_{\nu}\text{B}^{\text{1}}_{-\nu} \oplus (\text{B}^{\text{2}}_{\nu}\text{B}^{\text{1}}_{-\nu})^*$\\ 
\hline
\end{tabular}
    \caption{$\mathbf{b}^{\infty} \times {}^{\bar{1}}4 {}^1m {}^{\bar{1}}m$ particle-hole bilinears classification.}
    \label{tab:bilinear}
\end{table}

Any physical term in the Hamiltonian must be invariant under all symmetries of the magnetic state, meaning it must transform as the trivial (fully symmetric) irreducible corep, $\text{A}^1_+$. To construct such invariant terms, one takes the tensor product of operators acting on the different degrees of freedom, i.e., sublattice $\tau$, spin $\sigma$, momentum  $k$, and orbital. 

The table catalogs how the basis operators transform
\begin{itemize}
    \item Sublattice degrees of freedom ($\tau$): The identity $\tau_0$ and the sublattice exchange $\tau_x$ are fully symmetric $\text{A}^1_+$. In contrast, the staggered sublattice potential $\tau_z$ and the term $i\tau_y$ transform as $\text{A}^1_-$. They change sign under crystalline symmetries corresponding to exchange of the two magnetic sublattices.
    \item Spin degrees of freedom ($\sigma$): The identity matrix $\sigma_0$ is symmetric $\text{A}^1_+$. The longitudinal spin component $\sigma_z$ transforms as $\text{A}^1_-$ corresponding to the collinear magnetic order. It flips sign under operations containing the spin-flip $2_\perp$. The transverse spin components $\{\sigma_x, \sigma_y\}$ form a two-dimensional basis that transforms under the continuous spin-rotation as corep $\text{A}_\nu^1 \text{A}_{-\nu}^1$.
    \item Momentum and orbital spaces: The table lists basis functions of momentum, e.g., $1$, $k_x^2 - k_y^2$, $k_x k_y$, and $\{k_x, k_y\}$. Also, we list atomic orbitals, e.g., $s$, $d_{x^2-y^2}$, $d_{xy}$, $\{p_x, p_y\}$ based on how they transform under the spatial lattice operations.
\end{itemize}

By using the table as a set of building blocks, one can read off symmetry-allowed combinations. For instance, both the staggered sublattice potential $\tau_z$ and the longitudinal spin $\sigma_z$ transform as $\text{A}^1_-$, therefore, their direct tensor product $\tau_z \sigma_z$ transforms as the trivial representation ($\text{A}^1_- \otimes \text{A}^1_- = \text{A}^1_+$). This confirms that $\tau_z \sigma_z$ is a fully symmetric term, allowed in the Hamiltonian. In fact, this is  the altermagnetic order parameter. Similarly, one can construct anisotropic, momentum-dependent order parameters by combining specific spin matrices with spatial momentum functions. Here we list obtained invariant terms
\begin{align}
    \mathcal{O}_{00}(k)&= \tau_0\sigma_0,  \\ 
    \mathcal{O}_{x0}(k)&= \tau_x\sigma_0,  \\ 
    \mathcal{O}_{z0}(k)&= (k_x^2 - k_y^2)\tau_z\sigma_0, \\
    \mathcal{O}_{0z}(k)&= (k_x^2 - k_y^2)\tau_0\sigma_z,  \\ 
    \mathcal{O}_{xz}(k)&= (k_x^2 - k_y^2)\tau_x\sigma_z, \\
    \mathcal{O}_{zz}(k)&= \tau_z\sigma_z.
\end{align}

Following, the similar approach, we list the classification tables for the point group $4mm$ and magnetic point group $4'm'm$ in Tables~\ref{tab:4mmbilinear_rep} and \ref{tab:4'm'mbilinear_rep}. 
\begin{table}[h]
 \fontsize{9}{14}\selectfont
    \centering
    \begin{tabular}{|c|c|c|cHH|} 
\hline 
 &sublattice&spin&momentum&orbital&product\\ 
 \hline 
$\text{A}_{\text{1}}$ & $\tau_0, \tau_x$ & $\sigma_0$ & 1 & $s, d_{z^2}$ & \\ 
 \hline 
$\text{B}_{\text{1}}$ & $\tau_z, i\tau_y$ & &$k_x^2 -k_y^2$ & $d_{x^2-y^2}$ &\\ 
 \hline 
 $\text{A}_{\text{2}}$ & &  & $k_xk_y(k_x^2 -k_y^2)$ &  & \\ 
 \hline 
$\text{B}_{\text{2}}$ & & & $k_xk_y$& &\\ 
 \hline 
 $\text{E}$ & & & $\{k_x, k_y\}$& &\\ 
 \hline 
\end{tabular}
    \caption{$4mm$ particle-hole bilinears classification.}
    \label{tab:4mmbilinear_rep}
\end{table}
The parent point group $4mm$ (C$_{4\text{v}}$) allows for three invariants $\mathcal{O}_{00}(k)$, $\mathcal{O}_{x0}(k)$ and $\mathcal{O}_{z0}(k)$. Therefore, terms $\mathcal{O}_{0z}(k)$, $\mathcal{O}_{xz}(k)$ and $\mathcal{O}_{zz}(k)$ break the point group symmetry and describe the magentic order.
\begin{table}[h]
 \fontsize{9}{14}\selectfont
    \centering
    \begin{tabular}{|c|c|c|cHH|} 
\hline 
 &sublattice&spin&momentum&orbital&product\\ 
 \hline 
$\text{A}_{\text{1}}$ & $\tau_0, \tau_x$ & $\sigma_0$ & 1, $ik_xk_y$ & $s, d_{z^2}$ & \\ 
 \hline 
 $\text{A}_{\text{2}}$ &$\tau_z, i\tau_y$ &$\sigma_z$  & $k_x^2 -k_y^2$ &  & \\ 
 \hline 
 $\text{B}_{\text{1}}\text{B}_{\text{2}}$ & &$\{\sigma_x, \sigma_y \}$ & $\{k_x, k_y\}$& &\\ 
 \hline 
\end{tabular}
    \caption{$4'm'm$ particle-hole bilinears classification.}
    \label{tab:4'm'mbilinear_rep}
\end{table}

In the Shiba dual space, we classify BdG matrices. We note, that the symmetries here have transformed representations [see section on symmetry analysis in BdG picture of the main text]. The bilinears classification is shown in Table~\ref{tab:bilinear_pp}.
\begin{table}[h]
 \fontsize{9}{14}\selectfont
    \centering
    \begin{tabular}{|cHHHHHH|c|c|c|cHH|} 
\hline 
 &$\Gamma_n$&$R_{\phi}$$||$Ee&$R_{\phi}$$||$IC2y&$R_{\phi}$$||$IC2z&$2_{\perp}R_{\phi}||$C4z&$R_{\phi}\mathcal{T}2_{\perp}$$||$Ee& sublattice&spin&pseudospin&momentum&orbital&product\\ 
 \hline 
$\text{A}^{\text{1}}_{+}$&$\Gamma_1$ & $\left(
\begin{array}{c}
 1 \\
\end{array}
\right)$ & $\left(
\begin{array}{c}
 1 \\
\end{array}
\right)$ & $\left(
\begin{array}{c}
 1 \\
\end{array}
\right)$ & $\left(
\begin{array}{c}
 1 \\
\end{array}
\right)$ & $\left(
\begin{array}{c}
 1 \\
\end{array}
\right)$ & $\tau_0, i\tau_y$ & $\sigma_0$ && 1 & $s, d_{z^2}$ & \\ 
 \hline 
$\text{A}^{\text{1}}_{-}$ &$\Gamma_2$& $\left(
\begin{array}{c}
 1 \\
\end{array}
\right)$ & $\left(
\begin{array}{c}
 1 \\
\end{array}
\right)$ & $\left(
\begin{array}{c}
 1 \\
\end{array}
\right)$ & $\left(
\begin{array}{c}
 -1 \\
\end{array}
\right)$ & $\left(
\begin{array}{c}
 1 \\
\end{array}
\right)$ & $\tau_x, \tau_z$ &$\sigma_z$ &$\zeta_z$&$k_x^2 -k_y^2$ & $d_{x^2-y^2}$ &\\ 
 \hline 
$\text{A}^{\text{2}}_{-}$ &$\Gamma_3$& $\left(
\begin{array}{c}
 1 \\
\end{array}
\right)$ & $\left(
\begin{array}{c}
 -1 \\
\end{array}
\right)$ & $\left(
\begin{array}{c}
 -1 \\
\end{array}
\right)$ & $\left(
\begin{array}{c}
 -1 \\
\end{array}
\right)$ & $\left(
\begin{array}{c}
 1 \\
\end{array}
\right)$ & &&&$k_xk_y$ & $d_{xy}$&\\ 
 \hline 
 $\text{A}^{\text{2}}_{+}$&$\Gamma_4$ & $\left(
\begin{array}{c}
 1 \\
\end{array}
\right)$ & $\left(
\begin{array}{c}
 -1 \\
\end{array}
\right)$ & $\left(
\begin{array}{c}
 -1 \\
\end{array}
\right)$ & $\left(
\begin{array}{c}
 1 \\
\end{array}
\right)$ & $\left(
\begin{array}{c}
 1 \\
\end{array}
\right)$ & &&&$k_xk_y(k_x^2-k_y^2)$ & &$\text{A}^{\text{1u}}_{-}\otimes \text{A}^{\text{1}}_{-}$\\ 
 \hline 
$\text{B}^{\text{2}}_{0}\text{B}^{\text{1}}_{0}$&$\Gamma_9$ & $\left(
\begin{array}{cc}
 1 & 0 \\
 0 & 1 \\
\end{array}
\right)$ & $\left(
\begin{array}{cc}
 -1 & 0 \\
 0 & 1 \\
\end{array}
\right)$ & $\left(
\begin{array}{cc}
 -1 & 0 \\
 0 & -1 \\
\end{array}
\right)$ & $\left(
\begin{array}{cc}
 0 & -1 \\
 1 & 0 \\
\end{array}
\right)$ & $\left(
\begin{array}{cc}
 1 & 0 \\
 0 & 1 \\
\end{array}
\right)$ &&&&$\{k_x,k_y\}$&$\makecell{\{p_x,p_y\}, \\ \{d_{xz}, d_{yz} \}}$&\\ 
 \hline 
$\text{A}^{\text{1}}_{\nu}\text{A}^{\text{1}}_{-\nu}$ &$\Gamma_{11}$& $\left(
\begin{array}{cc}
 e^{i \nu  \phi } & 0 \\
 0 & e^{-i \nu  \phi } \\
\end{array}
\right)$ & $\left(
\begin{array}{cc}
 e^{i \nu  \phi } & 0 \\
 0 & e^{-i \nu  \phi } \\
\end{array}
\right)$ & $\left(
\begin{array}{cc}
 e^{i \nu  \phi } & 0 \\
 0 & e^{-i \nu  \phi } \\
\end{array}
\right)$ & $\left(
\begin{array}{cc}
 0 & e^{-i \nu  \phi } \\
 e^{i \nu  \phi } & 0 \\
\end{array}
\right)$ & $\left(
\begin{array}{cc}
 e^{i \nu  \phi } & 0 \\
 0 & e^{-i \nu  \phi } \\
\end{array}
\right)$ & &$\{\sigma_x, \sigma_y\}$&$\{\zeta_x, \zeta_y\}$& &&\\ 
 \hline 
$\text{A}^{\text{2}}_{\nu}\text{A}^{\text{2}}_{-\nu}$ &$\Gamma_{12}$& $\left(
\begin{array}{cc}
 e^{i \nu  \phi } & 0 \\
 0 & e^{-i \nu  \phi } \\
\end{array}
\right)$ & $\left(
\begin{array}{cc}
 -e^{i \nu  \phi } & 0 \\
 0 & -e^{-i \nu  \phi } \\
\end{array}
\right)$ & $\left(
\begin{array}{cc}
 -e^{i \nu  \phi } & 0 \\
 0 & -e^{-i \nu  \phi } \\
\end{array}
\right)$ & $\left(
\begin{array}{cc}
 0 & e^{-i \nu  \phi } \\
 e^{i \nu  \phi } & 0 \\
\end{array}
\right)$ & $\left(
\begin{array}{cc}
 e^{i \nu  \phi } & 0 \\
 0 & e^{-i \nu  \phi } \\
\end{array}
\right)$ &&&&&& $\text{A}^{\text{1}}_{\nu}\text{A}^{\text{1}}_{-\nu} \otimes \text{A}^{\text{2}}_{+}$ or $\text{A}^{\text{1}}_{\nu}\text{A}^{\text{1}}_{-\nu} \otimes \text{A}^{\text{2}}_{-}$\\ 
 \hline 
$\text{B}^{\text{2}}_{\mu}\text{B}^{\text{1}}_{-\mu}$ &$\Gamma_{15}$& $\left(
\begin{array}{cc}
 e^{i \mu  \phi } & 0 \\
 0 & e^{-i \mu  \phi } \\
\end{array}
\right)$ & $\left(
\begin{array}{cc}
 -e^{i \mu  \phi } & 0 \\
 0 & e^{-i \mu  \phi } \\
\end{array}
\right)$ & $\left(
\begin{array}{cc}
 -e^{i \mu  \phi } & 0 \\
 0 & -e^{-i \mu  \phi } \\
\end{array}
\right)$ & $\left(
\begin{array}{cc}
 0 & -e^{-i \mu  \phi } \\
 e^{i \mu  \phi } & 0 \\
\end{array}
\right)$ & $\left(
\begin{array}{cc}
 e^{i \mu  \phi } & 0 \\
 0 & e^{-i \mu  \phi } \\
\end{array}
\right)$  &&&&&&$\text{B}^{\text{2}}_{0}\text{B}^{\text{1}}_{0}\otimes\text{A}^{\text{1}}_{\nu}\text{A}^{\text{1}}_{-\nu} \to \text{B}^{\text{2}}_{\nu}\text{B}^{\text{1}}_{-\nu} \oplus (\text{B}^{\text{2}}_{\nu}\text{B}^{\text{1}}_{-\nu})^*$\\ 
\hline
\end{tabular}
    \caption{$\mathbf{b}^{\infty} \times {}^{\bar{1}}4 {}^1m {}^{\bar{1}}m$ BdG bilinears classification in Shiba dual space.}
    \label{tab:bilinear_pp}
\end{table}

\section{Particle-hole symmetry in the BdG formalism}\label{appendix_ph_symmetry}
The Bogoliubov-de Gennes (BdG) picture artificially doubles the Hilbert space. This leads to a mathematical redundancy. Two spinors $\tilde{\psi}_k$ and $(\tilde{\psi}_{-k}^\dagger)^T$ [see Eq.~(\ref{eq:BdG_operators})] are related by rearrangement of the terms by the particle-hole exchange matrix $\zeta_x$
\begin{equation}
    \tilde{\psi}_k = \zeta_x (\tilde{\psi}_{-k}^\dagger)^T.
\end{equation}
By substituting the relation into the Hamiltonian $H = \frac{1}{2} \sum_k \tilde{\psi}_k^\dagger \mathcal{H}(k) \tilde{\psi}_k$, we can obtain an internal constraint on the matrix $\mathcal{H}(k)$. We write explicitly
\begin{equation}
    H = \frac{1}{2} \sum_{k} \sum_{i,j} (\tilde{\psi}_k^\dagger)_i \mathcal{H}_{ij}(k) (\tilde{\psi}_k)_j.
\end{equation}
Using the relation $\tilde{\psi}_k = \zeta_x (\tilde{\psi}_{-k}^\dagger)^T$, we can substitute $(\tilde{\psi}_k)_j = \sum_l (\zeta_x)_{jl} (\tilde{\psi}_{-k}^\dagger)_l$ and $(\tilde{\psi}_k^\dagger)_i = \sum_m (\zeta_x)_{im} (\tilde{\psi}_{-k})_m$:
\begin{equation}
    H = \frac{1}{2} \sum_{k} \sum_{i,j,l,m} (\tilde{\psi}_{-k})_m (\zeta_x)_{im} \mathcal{H}_{ij}(k) (\zeta_x)_{jl} (\tilde{\psi}_{-k}^\dagger)_l.
\end{equation}
Rearranging the matrix elements gives the matrix product $\zeta_x \mathcal{H}(k) \zeta_x$
\begin{equation}
    H = \frac{1}{2} \sum_{k} \sum_{l,m} (\tilde{\psi}_{-k})_m \left( \zeta_x \mathcal{H}(k) \zeta_x \right)_{ml} (\tilde{\psi}_{-k}^\dagger)_l.
\end{equation}
We now apply the fermionic anticommutation relation, $(\tilde{\psi}_{-k})_m (\tilde{\psi}_{-k}^\dagger)_l = \delta_{ml} - (\tilde{\psi}_{-k}^\dagger)_l (\tilde{\psi}_{-k})_m$. The $\delta_{ml}$ term produces a constant trace that only shifts the zero-point energy, we drop it. The remaining part acquires a minus sign and swaps the spinor indices
\begin{equation}
    H = - \frac{1}{2} \sum_{k} \sum_{l,m} (\tilde{\psi}_{-k}^\dagger)_l \left( \zeta_x \mathcal{H}(k) \zeta_x \right)_{ml} (\tilde{\psi}_{-k})_m.
\end{equation}
Recognizing the matrix transposition, we can write this in matrix notation as
\begin{equation}
    H = - \frac{1}{2} \sum_{k} \tilde{\psi}_{-k}^\dagger \left( \zeta_x \mathcal{H}^T(k) \zeta_x \right) \tilde{\psi}_{-k}.
\end{equation}
Finally, changing the summation variable $k \rightarrow -k$ leads to the expression
\begin{equation}
    H = - \frac{1}{2} \sum_{k} \tilde{\psi}_{k}^\dagger \left( \zeta_x \mathcal{H}^T(-k) \zeta_x \right) \tilde{\psi}_{k}.
\end{equation}
For this expression to match our original definition $H = \frac{1}{2} \sum_k \tilde{\psi}_k^\dagger \mathcal{H}(k) \tilde{\psi}_k$, the matrix $\mathcal{H}(k)$ is forced to satisfy the following symmetry constraint
\begin{equation}
    \mathcal{H}(k) = - \zeta_x \mathcal{H}^T(-k) \zeta_x.
\end{equation}
We can define an anti-unitary particle-hole symmetry (PHS) operator $\mathcal{C} = \zeta_x \mathcal{K}$, where $\mathcal{K}$ is complex conjugation. Since the Hamiltonian is Hermitian ($\mathcal{H}^T = \mathcal{H}^*$), the constraint can be rewritten as
\begin{equation}
    \mathcal{C} \mathcal{H}(k) \mathcal{C}^{-1} = - \mathcal{H}(-k).
\end{equation}

\section{Symmetric pairing potentials in dual space}
We aim to construct symmetric terms in the Shiba-dual space. We consider symmetry transformation $g$ of the Nambu spinor $\tilde{\psi}_k$. The transformation in Eq.~(\ref{symetry_transform_c}) would lead to the expression
\begin{equation}
  D(g)=  \begin{pmatrix}
        W(g)\otimes U(g) & 0 \\
        0 &  W(g)^*\otimes U(g)^*
    \end{pmatrix}.
\end{equation}
the symmetry transformation doesn't mix Nambu blocks, and therefore, we can analyze cases independently. The invariance of bilinears $\Psi^{\dagger}_k M(k)\Psi_k$ was studied in Section~\ref{sym_anlysis}. We consider particle-particle bilinears  $\Psi^{\dagger}_k \Delta(k)\Psi_{-k}^{*}$, the matrix transformation takes the form
\begin{equation}
    \Delta(k) \to (W \otimes U )^{\dagger} \Delta(g^{-1}k) (W \otimes U)^{*}.
\end{equation}
The difference with the magnetic bilinears is the conjugation of the right hand operation $(W \otimes U)^{*}$. The representations for elements of $X$ and $X'$ are real matrices $\pm \tau_0\sigma_0$ and  $\pm i\tau_x\sigma_y$, i.e., they stay the same under conjugation. However, the SO(2) spin-rotation has the difference
\begin{equation}
    W(R_{\phi}||E)^*\otimes U(R_{\phi}||E)^* = \tau_0e^{i\phi\sigma_z/2}.
\end{equation}
The transformed bilinear takes the form
\begin{equation}
    \Delta(k_x, k_y) \to (\tau_0 \otimes  e^{i\tfrac{\phi}{2}\sigma_z}) \Delta(k_x, k_y)  (\tau_0 \otimes  e^{i\tfrac{\phi}{2}\sigma_z}).
\end{equation}
Under this transformation $\tau_0\sigma_x$ ($S=0$ triplet pairing) and $\tau_0\sigma_y$ (singlet pairing) stay invariant. On the other hand, $\tau_0\sigma_0$ and $\tau_0\sigma_z$ form a two-dimensional subspace with $S=1$ triplet pairings. The full classification is shown in Table~\ref{tab:bilinear_pp}. 
\begin{table}[h]
 \fontsize{9}{14}\selectfont
    \centering
    \begin{tabular}{|cHHHHHH|c|c|c|cH|} 
\hline 
 &$\Gamma_n$&$R_{\phi}$$||$Ee&$R_{\phi}$$||$IC2y&$R_{\phi}$$||$IC2z&$2_{\perp}R_{\phi}||$C4z&$R_{\phi}\mathcal{T}2_{\perp}$$||$Ee& sublattice&spin&momentum&orbital&product\\ 
 \hline 
$\text{A}^{\text{1}}_{+}$&$\Gamma_1$ & $\left(
\begin{array}{c}
 1 \\
\end{array}
\right)$ & $\left(
\begin{array}{c}
 1 \\
\end{array}
\right)$ & $\left(
\begin{array}{c}
 1 \\
\end{array}
\right)$ & $\left(
\begin{array}{c}
 1 \\
\end{array}
\right)$ & $\left(
\begin{array}{c}
 1 \\
\end{array}
\right)$ & $\tau_0, \tau_x$ & $i\sigma_y$ & 1 & $s, d_{z^2}$ & \\ 
 \hline 
$\text{A}^{\text{1}}_{-}$ &$\Gamma_2$& $\left(
\begin{array}{c}
 1 \\
\end{array}
\right)$ & $\left(
\begin{array}{c}
 1 \\
\end{array}
\right)$ & $\left(
\begin{array}{c}
 1 \\
\end{array}
\right)$ & $\left(
\begin{array}{c}
 -1 \\
\end{array}
\right)$ & $\left(
\begin{array}{c}
 1 \\
\end{array}
\right)$ & $\tau_z, i\tau_y$ &$\sigma_x$ &$k_x^2 -k_y^2$ & $d_{x^2-y^2}$ &\\ 
 \hline 
$\text{A}^{\text{2}}_{-}$ &$\Gamma_3$& $\left(
\begin{array}{c}
 1 \\
\end{array}
\right)$ & $\left(
\begin{array}{c}
 -1 \\
\end{array}
\right)$ & $\left(
\begin{array}{c}
 -1 \\
\end{array}
\right)$ & $\left(
\begin{array}{c}
 -1 \\
\end{array}
\right)$ & $\left(
\begin{array}{c}
 1 \\
\end{array}
\right)$ & &&$k_xk_y$ & $d_{xy}$&\\ 
 \hline 
 $\text{A}^{\text{2}}_{+}$&$\Gamma_4$ & $\left(
\begin{array}{c}
 1 \\
\end{array}
\right)$ & $\left(
\begin{array}{c}
 -1 \\
\end{array}
\right)$ & $\left(
\begin{array}{c}
 -1 \\
\end{array}
\right)$ & $\left(
\begin{array}{c}
 1 \\
\end{array}
\right)$ & $\left(
\begin{array}{c}
 1 \\
\end{array}
\right)$ & &&$k_xk_y(k_x^2-k_y^2)$ & &$\text{A}^{\text{1u}}_{-}\otimes \text{A}^{\text{1}}_{-}$\\ 
 \hline 
$\text{B}^{\text{2}}_{0}\text{B}^{\text{1}}_{0}$&$\Gamma_9$ & $\left(
\begin{array}{cc}
 1 & 0 \\
 0 & 1 \\
\end{array}
\right)$ & $\left(
\begin{array}{cc}
 -1 & 0 \\
 0 & 1 \\
\end{array}
\right)$ & $\left(
\begin{array}{cc}
 -1 & 0 \\
 0 & -1 \\
\end{array}
\right)$ & $\left(
\begin{array}{cc}
 0 & -1 \\
 1 & 0 \\
\end{array}
\right)$ & $\left(
\begin{array}{cc}
 1 & 0 \\
 0 & 1 \\
\end{array}
\right)$ &&&$\{k_x,k_y\}$&$\makecell{\{p_x,p_y\}, \\ \{d_{xz}, d_{yz} \}}$&\\ 
 \hline 
$\text{A}^{\text{1}}_{\nu}\text{A}^{\text{1}}_{-\nu}$ &$\Gamma_{11}$& $\left(
\begin{array}{cc}
 e^{i \nu  \phi } & 0 \\
 0 & e^{-i \nu  \phi } \\
\end{array}
\right)$ & $\left(
\begin{array}{cc}
 e^{i \nu  \phi } & 0 \\
 0 & e^{-i \nu  \phi } \\
\end{array}
\right)$ & $\left(
\begin{array}{cc}
 e^{i \nu  \phi } & 0 \\
 0 & e^{-i \nu  \phi } \\
\end{array}
\right)$ & $\left(
\begin{array}{cc}
 0 & e^{-i \nu  \phi } \\
 e^{i \nu  \phi } & 0 \\
\end{array}
\right)$ & $\left(
\begin{array}{cc}
 e^{i \nu  \phi } & 0 \\
 0 & e^{-i \nu  \phi } \\
\end{array}
\right)$ & &$\{\sigma_0, \sigma_z\}$& &&\\ 
 \hline 
$\text{A}^{\text{2}}_{\nu}\text{A}^{\text{2}}_{-\nu}$ &$\Gamma_{12}$& $\left(
\begin{array}{cc}
 e^{i \nu  \phi } & 0 \\
 0 & e^{-i \nu  \phi } \\
\end{array}
\right)$ & $\left(
\begin{array}{cc}
 -e^{i \nu  \phi } & 0 \\
 0 & -e^{-i \nu  \phi } \\
\end{array}
\right)$ & $\left(
\begin{array}{cc}
 -e^{i \nu  \phi } & 0 \\
 0 & -e^{-i \nu  \phi } \\
\end{array}
\right)$ & $\left(
\begin{array}{cc}
 0 & e^{-i \nu  \phi } \\
 e^{i \nu  \phi } & 0 \\
\end{array}
\right)$ & $\left(
\begin{array}{cc}
 e^{i \nu  \phi } & 0 \\
 0 & e^{-i \nu  \phi } \\
\end{array}
\right)$ &&&&& $\text{A}^{\text{1}}_{\nu}\text{A}^{\text{1}}_{-\nu} \otimes \text{A}^{\text{2}}_{+}$ or $\text{A}^{\text{1}}_{\nu}\text{A}^{\text{1}}_{-\nu} \otimes \text{A}^{\text{2}}_{-}$\\ 
 \hline 
$\text{B}^{\text{2}}_{\mu}\text{B}^{\text{1}}_{-\mu}$ &$\Gamma_{15}$& $\left(
\begin{array}{cc}
 e^{i \mu  \phi } & 0 \\
 0 & e^{-i \mu  \phi } \\
\end{array}
\right)$ & $\left(
\begin{array}{cc}
 -e^{i \mu  \phi } & 0 \\
 0 & e^{-i \mu  \phi } \\
\end{array}
\right)$ & $\left(
\begin{array}{cc}
 -e^{i \mu  \phi } & 0 \\
 0 & -e^{-i \mu  \phi } \\
\end{array}
\right)$ & $\left(
\begin{array}{cc}
 0 & -e^{-i \mu  \phi } \\
 e^{i \mu  \phi } & 0 \\
\end{array}
\right)$ & $\left(
\begin{array}{cc}
 e^{i \mu  \phi } & 0 \\
 0 & e^{-i \mu  \phi } \\
\end{array}
\right)$  &&&&&$\text{B}^{\text{2}}_{0}\text{B}^{\text{1}}_{0}\otimes\text{A}^{\text{1}}_{\nu}\text{A}^{\text{1}}_{-\nu} \to \text{B}^{\text{2}}_{\nu}\text{B}^{\text{1}}_{-\nu} \oplus (\text{B}^{\text{2}}_{\nu}\text{B}^{\text{1}}_{-\nu})^*$\\ 
\hline
\end{tabular}
    \caption{$\mathbf{b}^{\infty} \times {}^{\bar{1}}4 {}^1m {}^{\bar{1}}m$ particle-particle bilinears classification.}
    \label{tab:bilinear_pp}
\end{table}
We are ready to list invariants under the spin-point group transformations
\begin{align}
    \Delta_{0y}(k)&= i\tau_0\sigma_y, \label{D0y} \\ 
    \Delta_{xy}(k)&= i\tau_x\sigma_y, \label{Dxy} \\ 
    \Delta_{yy}(k)&= (k_x^2 - k_y^2)\tau_y\sigma_y,\label{Dyy} \\
    \Delta_{zy}(k)&= i(k_x^2 - k_y^2)\tau_z\sigma_y,\label{Dzy}  \\
    \Delta_{0x}(k)&= (k_x^2 - k_y^2)\tau_0\sigma_x, \label{D0x}  \\ 
    \Delta_{xx}(k)&= (k_x^2 - k_y^2)\tau_x\sigma_x,\label{Dxx} \\
    \Delta_{yx}(k)&= i\tau_y\sigma_x,\label{Dzx} \\
    \Delta_{zx}(k)&= \tau_z\sigma_x\label{Dzx}. 
\end{align}

\end{document}